\documentclass[a4paper,UKenglish,cleveref,,nolineno]{socg-lipics-v2021}
\usepackage[utf8]{inputenc}
\usepackage[T1]{fontenc}

\usepackage{amsfonts,amsmath,amssymb}
\usepackage{babel}
\usepackage{collect}
\usepackage{xspace}

\usepackage{algorithm}
\usepackage{algorithmic}

\usepackage{graphicx}
\usepackage{wrapfig}
\usepackage{xcolor}
\usepackage{tikz}
\usepackage{pgfplots}
\pgfplotsset{compat=1.18}

\usepackage{environ} 

\crefname{property}{property}{properties}
\crefname{constraint}{constraint}{constraints}

\renewcommand{\epsilon}{\varepsilon}

\newcommand{\NewMathVariable}[2]{\DeclareRobustCommand{#1}[0]{\ensuremath{#2}\xspace}}

\NewMathVariable{\Nbb}{\mathbb{N}}
\NewMathVariable{\Qbb}{\mathbb{Q}}
\NewMathVariable{\Rbb}{\mathbb{R}}
\NewMathVariable{\Zbb}{\mathbb{Z}}
\NewMathVariable{\Rnn}{\mathbb{R}_{\geq 0}}
\NewMathVariable{\Znn}{\mathbb{Z}_{\geq 0}}
\NewMathVariable{\Zp}{\mathbb{Z}_{+}}

\usepackage{mathtools}

\makeatletter
\newcommand{\authorcommands}[4][blue!80!black]{%
    \expandafter\def\csname#2m\endcsname##1{\marginpar{$\leftarrow$\fbox{#4}}\footnote{$\Rightarrow$~{\sf ##1 --#3}}}
    \expandafter\def\csname #2\endcsname{\@ifstar{\csname @#2\endcsname}{\csname @@#2\endcsname}}
    \expandafter\def\csname @#2\endcsname##1{\textcolor{#1}{[#3: ##1]}}
    \expandafter\def\csname @@#2\endcsname##1{\par\noindent\textcolor{#1}{#3: ##1}\par}
}
\newcommand{\noauthorcommands}[4][blue!80!black]{%
    \expandafter\def\csname#2m\endcsname##1{}
    \expandafter\def\csname#2\endcsname##1{}
}
\makeatother

\pdfoutput=1
\hideLIPIcs

\graphicspath{{./figures/}}

\title{Airports and Railways: Improved Approximations and Hardness}

\titlerunning{Airports and Railways: Improved Approximations and Hardness} 

\author{Hossein Jowhari}
{K. N. Toosi University of Technology, Tehran, Iran}
{jowhari@kntu.ac.ir}
{https://orcid.org/0000-0001-9032-9958}{}

\author{Shamisa Nematollahi}
{Télécom SudParis, Institut Polytechnique de Paris, Palaiseau, France}
{shamisa.nematollahi@telecom-sudparis.eu}
{https://orcid.org/0009-0009-0486-8724}{}

\authorrunning{H. Jowhari and S. Nematollahi} 

\Copyright{Hossein Jowhari and Shamisa Nematollahi} 


\keywords{Airports and Railways, Unsplittable Demand, Approximation Algorithms, Bicriteria Approximation, Capacitated Facility Location}
\category{} 

\relatedversion{} 

\EventEditors{John Q. Open and Joan R. Access}
\EventNoEds{2}
\EventLongTitle{42nd Conference on Very Important Topics (CVIT 2016)}
\EventShortTitle{CVIT 2016}
\EventAcronym{CVIT}
\EventYear{2016}
\EventDate{December 24--27, 2016}
\EventLocation{Little Whinging, United Kingdom}
\EventLogo{}
\SeriesVolume{42}
\ArticleNo{23}

\authorcommands[red!70!black]{shamisa}{Shamisa}{S}

\makeatother

\usepackage{babel}
\usepackage{graphicx}

\begin{document}
\maketitle
\begin{abstract}
We study the metric Airports and Railways problem (AR), which combines capacitated facility location with network design. An instance consists of a set of cities with airport opening costs and metric railway costs, together with a uniform capacity \(k\). The goal is to partition the cities into connected components, each containing exactly one open airport and at most
\(k\) cities, while minimizing the total airport opening and railway routing cost. We also consider the unsplittable-demand variant (ARUD), in which cities may have nonuniform demands and the total demand served by each airport is bounded by \(k\).

We obtain improved approximation guarantees for both problems under several metric and capacity assumptions. 
For metric ARUD we give a polynomial time \((3,3)\)-bicriteria approximation: the cost is at most 3 times the optimum under the original capacity constraints, while every connected component of the output has total demand strictly less than \(3k\). This improves the previous \((8,4)\)-bicriteria guarantee and, in particular, does not require the demands to be polynomially bounded in the number of cities.

For metrics AR, we obtain a bicriteria tradeoff: for every positive integer \(q\) such that \(k/q\) is integral, there is a polynomial time \((2+q,\,1+1/q)\)-bicriteria approximation, where the first factor bounds the cost relative to an optimum satisfying the original capacity \(k\), and the second factor bounds the capacity augmentation.
This improves the previously known bicriteria tradeoff for the same capacity augmentation; in particular, \(q=1\) improves the previous \((4,2)\) guarantee to \((3,2)\).

For AR on tree metrics, we give a polynomial time \(\left(3-\frac{2}{k-1}\right)\)
approximation for every \(k\geq 2\), without violating the capacity constraint.
We also establish the first APX-hardness result for AR, showing that the problem is APX-hard even on tree metrics. 
\end{abstract}

\section{Introduction}
\label{sec:intro}
Consider a collection of cities that must be connected through a transportation network consisting only of airports and railways. Opening an airport in every city may be prohibitively expensive, so only a subset of the cities can host airports, while the remaining cities must reach an airport through the railway network. Moreover, an airport has limited capacity and therefore cannot serve an arbitrarily large number of cities. The resulting design problem is to decide where to open airports and how to build the railway network so that every city is served, the airport capacities are respected, and the total infrastructure cost is minimized.

From a combinatorial optimization perspective, this leads to the \emph{Airports and Railways problem} (AR), which combines capacitated facility location with network design. We are given a complete undirected graph \(G=(V,E)\), whose vertices represent cities, a nonnegative opening cost \(a:V\to\mathbb{R}_{\geq 0}\), a metric routing cost function \(\ell:E\to\mathbb{R}_{\geq 0}\), and an airport capacity \(k\in\mathbb{Z}_{>0}\). The goal is to partition the cities into connected components and open exactly one airport in each component. Since the routing costs are nonnegative, each component may be assumed to be a tree. In the unit demand setting, every component may contain at most \(k\) cities. Thus, a feasible solution consists of a set \(A\subseteq V\) of open airports and a collection \(\mathcal R\) of vertex disjoint trees partitioning \(V\), with exactly one airport in each tree \(T\in\mathcal R\) and \(|V(T)|\leq k\). Its cost is \(\sum_{u\in A} a(u)+\sum_{T\in\mathcal R}\ell(T).\)
We also study \emph{Airports and Railways with Unsplittable Demand} (ARUD). Here each city \(v\) has an integral demand \(b(v)>0\), which must be served entirely by the airport in its component. The capacity constraint therefore becomes \(b(V(T)):=\sum_{v\in V(T)} b(v)\leq k\)
for every component \(T\). The original AR problem is precisely the unit demand special case \(b(v)=1\) for every city.

The AR framework was introduced in~\cite{AAM16}, where AR was studied in the two dimensional Euclidean setting. AR was shown to be NP-hard even with uniform opening costs, while a PTAS was obtained for this case; when the capacity is unbounded, AR can be solved exactly in polynomial time even with arbitrary opening and routing costs. The study of AR was subsequently extended to general metrics in~\cite{AAKM18}. In particular, for every \(0<p\leq 1\) such that \(pk\) is integral, a \((\frac{4}{3}(2+\frac{1}{p}),\,1+p)\)-bicriteria approximation was obtained, where the first factor bounds the cost and the second allows capacity augmentation. More recently, a \(2\)-approximation for uniform opening costs and an \(O(\log n)\)-approximation for arbitrary opening costs were obtained for general metrics~\cite{ST24}.

The unsplittable demand variant exhibits an additional difficulty. Previous work showed that ARUD does not admit a polynomial time approximation without capacity violation, even when the demands are polynomially bounded, and gave an \((8,4)\)-bicriteria approximation when the total demand is polynomially bounded~\cite{JowhariNematollahi2025}. Thus, both obtaining stronger bicriteria guarantees for ARUD and understanding the approximability of AR without capacity augmentation remain natural questions.

Salavatipour and Tian~\cite{ST24} highlighted the approximability of AR as an open problem, even for restricted metric classes such as tree metrics. We partially resolve this question by establishing the first APX-hardness result for AR, showing that the problem is APX-hard even on tree metrics and thus admits no PTAS unless \(\mathrm{P}=\mathrm{NP}\). At the same time, we develop improved approximation algorithms for tree and general metrics, as well as improved bicriteria guarantees for AR and ARUD. We next summarize our results and outline the key ideas behind the corresponding algorithms and hardness result.

\subsection{Our Contribution and Technical Overview}
\label{sec:overview}

Our first contribution, presented in Section~\ref{sec:direct-three-three}, is a direct algorithm for metric ARUD. We begin by ignoring the capacity constraints and computing an optimal solution to the resulting uncapacitated instance using the polynomial time algorithm of~\cite{AAM16}; at this stage, each connected component contains one airport but may have arbitrarily large total demand. Following the approach of~\cite{AAKM18}, we transform these components into paths, divide the paths into consecutive groups of controlled demand, and assign an airport to each group using minimum cost matching. The main difficulty is that an airport selected for one group may lie in another group, and removing it from that group may increase routing cost. Our key idea is to locally exchange the assignments of the selected airports in these cases. These exchanges do not increase the opening or routing cost and allow the final solution to be constructed using metric shortcutting without any additional cost. Unlike the previous \((8,4)\)-bicriteria algorithm~\cite{JowhariNematollahi2025}, whose polynomial running time guarantee requires the demands to be polynomially bounded in \(n\), our algorithm runs in polynomial time without this assumption. This yields the following improved guarantee.

\begin{theorem}
\label{thm:direct-three-three}
There is a polynomial time \((3,3)\)-bicriteria approximation algorithm for metric ARUD. More precisely, for every metric instance \(I=(G,a,\ell,b,k)\), it computes a solution \((A,R)\) satisfying \(\operatorname{cost}(A,R)\le 3\,\mathrm{OPT}(I)\) and \(b(V(T))<3k,\) for every connected component \(T\in R\).
\end{theorem}
In Section~\ref{sec:improved-ar-bicriteria}, we apply the same construction to the unit demand setting, obtaining the following general tradeoff.
 In particular, it yields a polynomial time \((3,2)\)-bicriteria approximation, improving the previous \((4,2)\)-bicriteria guarantee of~\cite{AAKM18}.
\begin{corollary}
\label{thm:improved-ar-bicriteria}
For every metric AR instance \(I=(G,a,\ell,k)\) and let \(q,s\in\mathbb{Z}_+\) satisfy \(k=qs\), there is a polynomial time \(\left(2+q,\;1+\frac{1}{q}\right)\)-bicriteria approximation algorithm. More precisely, the algorithm returns a solution \((A,R)\) satisfying
\(\operatorname{cost}(A,R)\leq(2+q)\,\mathrm{OPT}(I)\) and
\(|V(T)|\leq\left(1+\frac{1}{q}\right)k\) for every \(T\in R.\) In particular, setting \(q=1\) gives a polynomial time \((3,2)\)-bicriteria approximation for metric AR.
\end{corollary}
In Section~\ref{sec:ar-tree}, we give a constant factor approximation algorithm for AR on tree metrics without violating the capacity constraint. The unique path structure of the tree allows us to describe the routing requirements through the balance across each edge. Given a set of open airports and the number of cities to be assigned to each one, this balance determines how many cities must cross each edge. Since every connected component contains at most \(k-1\) cities in addition to its airport, these balances provide a lower bound on the routing cost. (This strengthens the lower bound provided by the \(AR'\) relaxation studied in~\cite{ST24}.) A bottom-up dynamic program finds the airport set, the assignment requirements that minimize the opening cost, and this routing lower bound.
We then route the cities to the selected airports, partition them into groups of at most \(k-1\) cities, and assign these groups to the airports using a minimum cost perfect matching.
This yields the following result.

\begin{theorem}
\label{thm:ar-tree}
For every \(k\ge 2\), there is a polynomial time \(\left(3-\frac{2}{k-1}\right)\)-approximation algorithm for AR on tree metrics. 
\end{theorem}
For \(k=2\), the approximation factor in Theorem~\ref{thm:ar-tree} equals \(1\), so the algorithm solves AR exactly on tree metrics. Polynomial time exact algorithms for this case are already known for AR and even ARUD on general metrics~\cite{JowhariNematollahi2025}.

On the negative side, in Section~\ref{sec:apx-hard-ar-tree} we show that AR is APX-hard even on tree metrics. The result is obtained through a gap-preserving reduction from Gap-\(3\)-Partition, yielding the following theorem.

\begin{theorem}
\label{thm:apx-hard-ar-tree}
There exists a constant \(\delta>0\) such that, unless \(\mathrm{P}=\mathrm{NP}\), AR on tree metrics cannot be approximated in polynomial time within a factor of \(1+\delta\).
\end{theorem}
\subsection{Related Work}
\label{sec:related-work}

For uncapacitated facility location, the best known approximation factor is \(1.488\)~\cite{Li13}, while the problem is hard to approximate within a factor of \(1.463\)~\cite{GuhaKhuller99}.
Two closely related capacitated network design problems are Capacitated Tree Covering and Capacitated Minimum Spanning Tree (CMST). In Capacitated Tree Covering, the vertices are partitioned into vertex disjoint trees of bounded total demand, while paying for both the tree edges and the number of components. For the corresponding Capacitated Cycle Covering problem, a \((2+2/7)\)-approximation is known based on a tree-cover LP and a rounding procedure~\cite{Trobst2019,TraubTrobst2022}. The CMST problem instead has a single prescribed root and seeks a minimum cost collection of capacity bounded subtrees connected to this root. A
\((2+\gamma)\)-approximation is known for metric CMST, where \(\gamma\leq 2\) is the ratio between the minimum Steiner tree and minimum spanning tree costs~\cite{JothiRaghavachari2005}.

Another way of combining facility location and network design is to impose capacities on the network edges rather than on the facilities. In the capacitated-cable facility location problem~\cite{RaviSinha2006}, facilities are opened and client demands are routed to them through a shared network, while copies of a cable of fixed capacity are installed on the edges so that the installed capacity supports the routed demand. A \(2.87\)-approximation is known for unit demands, and an \(O(k)\)-approximation is known when \(k\) cable types are available. More generally, in Buy-at-Bulk Facility Location (BBFL), edge capacity can be purchased using different cable types whose costs exhibit economies of scale, so that larger capacities have lower cost per unit. An
\(O(\log n)\)-approximation is known for the general unsplittable setting~\cite{MeyersonMunagalaPlotkin2000}, while a PTAS is known on trees for the unit demand and splittable demand variants~\cite{NematollahiVaz2026}. A related variant is Buy-at-Bulk Connected Facility Location, where the open facilities must additionally be connected by a core network. Constant factor approximation algorithms are known for this problem~\cite{BleyRezapour2016,FriggstadEtAl2019}.

\section{Preliminaries}
\label{sec:prelim}


\subsection{Problem Definition}
Let \(G=(V,E)\) be a complete undirected graph with \(|V|=n\), where the vertices represent cities and the edges represent potential links on which railways may be installed. The graph is equipped with a vertex cost function \(a:V\to\mathbb{R}_{\geq 0},\) where \(a(u)\) is the cost of opening an airport at city \(u\), and a metric edge cost function \(\ell:E\to\mathbb{R}_{\geq 0}\). The function \(\ell\) satisfies the triangle inequality: \(\ell(u,w)\leq \ell(u,v)+\ell(v,w)\)
for all \(u,v,w\in V.\)
For a tree \(T\), define \( \ell(T):=\sum_{e\in E(T)}\ell(e). \) A solution is a pair \((A,\mathcal R)\), where \(A\subseteq V\) is the set of cities at which airports are opened and \(\mathcal R\) is a collection of vertex disjoint trees whose partition \(V\). Each tree \(T\in \mathcal R\) must contain exactly one open airport, which serves all cities in \(V(T)\). The cost of the solution is
\[
\operatorname{cost}(A,\mathcal R)
:=
\sum_{u\in A}a(u)
+
\sum_{T\in \mathcal R}\ell(T).
\]

\subparagraph*{Airports and Railways (AR).}
An instance of the metric Airports and Railways problem is given by \((G,a,\ell,k),\) where \(k\in\mathbb{Z}_+\) is the airport capacity. Every city has unit demand, meaning that each connected component of a feasible solution may contain at most \(k\) vertices. A solution \((A,\mathcal R)\) is
feasible if \(|V(T)|\leq k\) for every \(T\in \mathcal R.\) The objective is to find a feasible solution of minimum cost.

\subparagraph*{Airports and Railways with Unsplittable Demand (ARUD).} An instance of metric ARUD is given by \((G,a,\ell,b,k),\) where \(b:V\to\mathbb{Z}_+\)
specifies the demand of each city and \(k\in\mathbb{Z}_{>0}\) is the airport capacity. We assume that \(b(v)\leq k\) for every \(v\in V\). For \(X\subseteq V\), define \( b(X):=\sum_{v\in X}b(v).\)
The demand of each city is unsplittable and must be served entirely by the unique airport in its connected component. Thus, a solution \(S=(A,\mathcal R)\) is feasible if \(b(V(T))\leq k\) for every \(T\in \mathcal R.\)
The objective is to minimize \(\operatorname{cost}(A,\mathcal R)\). 
AR is precisely the special case of ARUD in which \(b(v)=1\) for every \(v\in V\).
We write \(\mathrm{OPT}\) for the minimum cost of a feasible solution under the original capacity \(k\).

\subparagraph*{Bicriteria approximation.}
Let \(I=(G,a,\ell,b,k)\) be an instance of ARUD, and let \(\mathrm{OPT}(I)\) denote an optimal solution to \(I\) under the
original capacity \(k\). Let \(\alpha\geq 1\) and \(\beta\geq 1\), an algorithm is called an \((\alpha,\beta)\)-bicriteria approximation algorithm for ARUD if, given \(I\), it returns a solution \((A,\mathcal R)\) satisfying
\(\operatorname{cost}(A,R) \leq \alpha\, \operatorname{cost}\bigl(\mathrm{OPT}(I)\bigr).\) The capacity of each connected component may be violated by a factor of at most \(\beta\); that is, \( b(V(T))\leq \beta k\) for every \(T\in \mathcal R.\)
For AR, the corresponding capacity requirement is \(|V(T)|\leq \beta k\) for every \(T\in \mathcal R.\)

\subsection{Useful Lemmas}
\begin{lemma}[Hall Theorem~\cite{Hall1935}]
\label{thm:hall}
Let \(H=(X\cup Y,E)\) be a finite bipartite graph with parts \(X,Y\). For \(S\subseteq X\), let \(\mathcal N_H(S)\subseteq Y\) denote the set of neighbors of \(S\). Then \(H\) contains a matching covering every vertex of \(X\) if and only if \(|\mathcal N_H(S)|\geq |S|\) for every \(S\subseteq X\).
\end{lemma}

\begin{lemma}[Minimum-cost matching~\cite{Tardos85}, {\cite[Theorem~21.9]{Schrijver2003}}]\label{lem:mcm}
Let $H=(X\cup Y,E)$ be a bipartite graph with $|X|\le|Y|$ and let $c:E\to\mathbb{R}$ be an arbitrary cost function.
One can decide in strongly polynomial time whether $H$ has a matching covering every vertex of $X$ (a perfect matching if $|X|=|Y|$),
and if so compute such a matching of minimum total cost.
\end{lemma}

\section{A Direct \(\mathbf{(3,3)}\)-Approximation for Metric ARUD}
\label{sec:direct-three-three}

We describe the algorithm in the following steps. We first compute an optimal uncapacitated solution, transform its connected components into paths, and partition paths into weighted blocks. We then assign the blocks injectively to airports using a minimum cost bipartite matching.  Finally, we eliminate assignment conflicts before constructing the feasible solution, ensuring that the required modifications incur no additional cost. Throughout the construction, we track both the total cost and the capacity violation, leading to the \((3,3)\)-bicriteria guarantee.

\subparagraph{Step 1: Computing an uncapacitated solution~\cite{AAKM18}.}\label{1} We first remove the capacity constraints and compute an optimal solution \(S_0=(A_0,\mathcal{T}_0)\) for the resulting uncapacitated AR instance. The uncapacitated problem is solvable in polynomial time; see~\cite{AAM16}. Let \(F_0:=\sum_{u\in A_0}a(u)\) and \(E_0:=\sum_{T\in\mathcal{T}_0}\ell(T)\) denote its opening and routing costs, respectively. Since the uncapacitated problem is a relaxation of ARUD, the cost accumulated after this step satisfies \(F_0+E_0\leq \mathrm{OPT}.\)

\subparagraph{Step 2: Transforming trees into paths~\cite{AAKM18}.}\label{2}
For every tree \(T_i\in\mathcal{T}_0\), rooted at its unique airport \(r_i\), we double its edges, traverse the resulting Eulerian graph, and shortcut repeated vertices using the triangle inequality. 
This gives a path \(P_i\) that starts at \(r_i\), visits every vertex of \(T_i\), and satisfies \(\ell(P_i)\leq 2\ell(T_i).\)
Let \(P:=\sum_i\ell(P_i)\). Since \(P\leq 2E_0\) and the opening cost remains \(F_0\), the cost accumulated after this step satisfies
\begin{align}
    F_0+P \leq F_0+2E_0 \leq 2(F_0+E_0) \leq 2\,\mathrm{OPT}.
    \label{eq:step2}
\end{align}

\subparagraph{Step 3: Forming weighted blocks.}\label{3}
Let \(P_i:=r_i-\cdots-v_i\), we process each path \(P_i\) from \(v_i\) toward \(r_i\). Starting with an empty set, we add consecutive vertices until the accumulated demand first becomes at least \(k\); these vertices form a \emph{block}. We then restart the procedure on the remaining part of the path. When the remaining unprocessed subpath has total demand smaller than \(k\), it becomes the remainder \(Q_i\). Every nonempty remainder contains the original
airport \(r_i\).
The blocks represent the parts of the solution that must be assigned to airports. Each remainder \(Q_i\) is already assigned to its original airport \(r_i\) and therefore does not participate in the assignment.

\begin{observation}
\label{lem:weighted-block-size}
For every block \(B\in\mathcal{B}\), \( k\le b(B)<2k.\) 
Every nonempty remainder \(Q_i\) satisfies \(b(Q_i)<k\).
\end{observation}

\subparagraph{Step 4: Assigning blocks to airports.}\label{4} 
Let \(\mathcal{B}\) denote the collection of blocks. We construct a complete bipartite graph \(H\) with parts \((\mathcal{B},V)\). An edge \((B,u)\) represents block \(B\) to an airport at \(u\). For every
\(B\in\mathcal{B}\) and \(u\in V\), define \(d(B,u):=\min_{v\in B}\ell(v,u)\)
and assign the edge \((B,u)\) with cost
\[
\gamma(B,u):=
d(B,u)+
\begin{cases}
0, & u\in A_0,\\
a(u), & u\notin A_0.
\end{cases}
\]
The first term is the cost of connecting \(B\) to \(u\). If \(u\in A_0\), its opening cost has already been included in \(F_0\); otherwise, \(a(u)\) is charged for opening a new airport at \(u\).
We are looking for a minimum cost matching in \(H\) that covers every block in \(\mathcal{B}\). Since the blocks are vertex disjoint, such a matching always exists. We compute a minimum cost matching covering \(\mathcal{B}\) in polynomial time (Lemma~\ref{lem:mcm}).
Let \(M\) be such a matching and define \(\phi(B)=u\) if and only if \((B,u)\in M.\) Then \(\phi:\mathcal{B}\to V\) is injective: every block is assigned to exactly one vertex, and every vertex receives at most one block. Equivalently, \(\phi\) is a bijection between \(\mathcal{B}\) and \(\phi(\mathcal{B})\), the set of airports selected for the blocks. Consequently, the opening cost of each new selected airport is charged exactly once.

For each block \(B\), let \(a_B:=\phi(B)\) and choose a \emph{connector vertex} \(c_B\in\arg\min_{v\in B}\ell(v,a_B).\)
If \(a_B\notin B\), we add the connection edge \(\{c_B,a_B\}\), which connects the entire block \(B\) to its assigned airport \(a_B\). Its cost is \(\ell(c_B,a_B)=d(B,a_B).\) If \(a_B\in B\), we set \(c_B=a_B\), and no connection edge is required. Both $a_B$ and $c_B$ depend on the assignment $\phi$; for simplicity, we suppress this dependence from the notation.

\begin{lemma}
\label{lem:weighted-assignment-cost}
The total assignment cost of the minimum cost matching computed in Step~4 is at most \(\mathrm{OPT}\). (Proof in Appendix~\ref{sec:appendix:direct-three-three})
\end{lemma}

\subparagraph{Step 5: Conflict elimination procedure.}\label{5}
A selected airport may lie in a block different from the block that it serves. In most such cases, the airport can later be deleted from its original path and moved to its assigned component at no cost. The only case that may cause a problem is when the selected airport
is already the connector of the block containing it.
In that case, deleting the airport would remove the two path edges incident to it and the edge connecting that block to its assigned airport. 
We would then need to reconnect its two neighboring vertices to each other and reconnect the block to its assigned airport, which could increase the cost.
We call this situation an \emph{assignment conflict}. Suppose that \(u=\phi(B)\) lies in another block \(C\neq B\) and is the connector \(c_C\) of \(C\). Let \(w:=\phi(C)\). We eliminate the conflict by swapping the two assignments: set \(\phi'(B):=w\) and \(\phi'(C):=u\), while leaving all other assignments unchanged. After the swap, \(u\) serves the block \(C\) containing it and
therefore does not need to be removed from \(C\).

We set \(c'_C:=u\), so no connection edge is needed for \(C\).
If \(w\in B\), we set \(c'_B:=w\), and \(B\) also needs no connection edge.
Otherwise, we keep \(c'_B:=c_B\) and connect \(c_B\) to \(w\).
All other connectors remain unchanged. By the triangle inequality,
\[
\ell(c'_B,w)+\ell(c'_C,u)
\le \ell(c_B,u)+\ell(u,w)
= \ell(c_B,u)+\ell(c_C,w).
\]
Thus, the total routing cost of the two affected blocks does not increase.
The swap also preserves injectivity and the set of selected airports,
so the opening cost remains unchanged.
\begin{lemma}
\label{lem:conflict-swap}
Suppose that \(u\) is a conflict contained in a block \(C\). Let \(B\) be the unique block satisfying \(\phi(B)=u\), and let \(w:=\phi(C)\neq u\). Swapping the assignments of \(B\) and \(C\) removes the conflict at \(u\), creates no new conflict, and does not increase the opening or routing cost. 
\end{lemma}
\begin{proof}
Before the swap, the combined routing cost of \(B\) and \(C\) is \(\ell(c_B,u)+\ell(c_C,w)=\ell(c_B,u)+\ell(u,w)\), where the equality follows from \(c_C=u\). After the swap, \(C\) is assigned to \(u\), which already lies in \(C\), so it requires no connection edge. If \(w\in B\), then \(B\) also requires no connection edge. Otherwise, we keep \(c_B\) as the connector of \(B\) and connect it to \(w\). By the triangle inequality, \(\ell(c_B,w)\leq \ell(c_B,u)+\ell(u,w).\)
Thus, the combined routing cost of \(B\) and \(C\) does not increase. The set of selected airports remains unchanged, and hence the opening cost is unchanged. Injectivity is also preserved because \(u\) and \(w\) are simply exchanged.

It remains to verify that no new conflict is created. In \(C\), the connector \(u\) is now the airport assigned to \(C\), so the conflict at \(u\) is removed. If \(w\in B\), we set the connector of \(B\) to \(w\), which is also its assigned airport. If \(w\notin B\), we keep the old connector \(c_B\). Since \(B\) and \(C\) are disjoint, we have \(c_B\neq u\), and \(w\notin B\) implies \(c_B\neq w\). Therefore, if \(c_B\) is a selected airport, it was already a conflict before the swap. All other blocks retain their assignments and connectors, so their conflict status is unchanged.

Each swap removes one conflict and creates no new conflict. Hence, the number of conflicts strictly decreases after every swap. Since the assignment selects exactly \(|\mathcal{B}|\) airports, there are at most \(|\mathcal{B}|\) conflicts, and the procedure terminates after at most \(|\mathcal{B}|\) swaps. Each conflict can be found and each swap can be performed in polynomial time. Moreover, every swap leaves the opening cost unchanged and does not increase the routing cost. The resulting assignment is therefore conflict-free and preserves the cost bound obtained in \emph{Step~4}.
\end{proof}
\subparagraph{Step 6: Constructing the final solution.}
After all conflicts have been removed, consider each selected airport \(a_B=\phi(B)\). If \(a_B\in B\), no modification is needed. 
Suppose first that \(a_B\) lies in another block \(B'\neq B\). Since the assignment is conflict-free after \emph{Step~5}, \(a_B\neq c_{B'}\). We remove \(a_B\) from the subpath of \(B'\). If it has two path neighbors, we connect them directly; if it is an endpoint, we simply delete its incident path edge. By the triangle inequality, this operation does not increase the path length. The connection edge \(\{c_B,a_B\}\) then attaches \(a_B\) to the block \(B\) that it serves.

Suppose next that \(a_B\in Q_i\). If \(a_B\neq r_i\), we remove it from \(Q_i\) in the same way and attach it to \(B\) through \(\{c_B,a_B\}\). If \(a_B=r_i\), we keep \(r_i\) in \(Q_i\), and the edge \(\{c_B,r_i\}\) joins \(B\) and \(Q_i\) into one component rooted at \(r_i\).

After all selected airports have been processed, every block is connected to exactly one selected airport. Each nonempty remainder that has not been joined to a block remains a separate component rooted at its original airport. Finally, every original airport that is neither selected for a block nor the root of a nonempty remainder is closed.
\begin{lemma}
\label{lem:zero-cost-repair}
After Step~6, the algorithm produces a collection of vertex disjoint trees covering \(V\), each containing exactly one open airport. Moreover, Step~6 does not increase the total routing cost. (Proof in Appendix~\ref{sec:appendix:direct-three-three})
\end{lemma}

\begin{lemma}
\label{lem:three-capacity}
After Step~6, every connected component of the solution has total demand strictly smaller than \(3k\). (Proof in Appendix~\ref{sec:appendix:direct-three-three})
\end{lemma}

We now combine the preceding lemmas to prove Theorem~\ref{thm:direct-three-three}.

\begin{proof}[Proof of Theorem~\ref{thm:direct-three-three}]
We first bound the two contributions to the solution cost: the cost inherited from the uncapacitated solution and the additional cost of assigning blocks to airports. 
Recall that \(F_0\) and \(E_0\) denote, respectively, the opening and routing costs of the optimal uncapacitated solution computed in \emph{Step~1}. By \emph{Step~1}, \(F_0+E_0\leq\mathrm{OPT}(I)\), and the paths constructed in \emph{Step~2} have total length at most \(2E_0\). Since forming the blocks and remainders only removes path edges, we obtain
\begin{equation}
\label{eq:base-cost-bound}
F_0+2E_0
\leq 2(F_0+E_0)
\leq 2\,\mathrm{OPT}(I).
\end{equation}
Let \(\operatorname{cost}_{\mathrm{assign}}\) denote the cost of the minimum cost assignment computed in \emph{Step~4}, including the opening costs of new selected airports and the costs of all connection edges.
Lemma~\ref{lem:weighted-assignment-cost} gives
\begin{equation}
\label{eq:assignment-cost-bound}
\operatorname{cost}_{\mathrm{assign}}\leq \mathrm{OPT}(I).
\end{equation}
By Lemma~\ref{lem:conflict-swap}, eliminating assignment conflicts does not increase \(\operatorname{cost}_{\mathrm{assign}}\). Lemma~\ref{lem:zero-cost-repair} shows that \emph{Step~6} produces vertex disjoint trees covering \(V\), each containing exactly one open airport, without increasing the routing cost. Closing unused original airports can only decrease the opening cost. Consequently, by inequalities~\eqref{eq:base-cost-bound} and~\eqref{eq:assignment-cost-bound}, we have
\[
\operatorname{cost}(A,\mathcal R)
\leq F_0 + 2E_0 +\operatorname{cost}_{\mathrm{assign}}
\leq 2\,\mathrm{OPT}(I)+\mathrm{OPT}(I)
=3\,\mathrm{OPT}(I).
\]
Moreover, Lemma~\ref{lem:three-capacity} shows that every output component has total demand strictly smaller than \(3k\). Hence, the output satisfies \((3,3)\)-bicriteria guarantee.

The optimal uncapacitated solution can be computed in polynomial time. Constructing the paths, forming the blocks, and computing the assignment costs require polynomial time in the input size. The bipartite matching instance has at most \(|V|\) block vertices and \(|V|\) potential-airport vertices and can therefore be solved in polynomial time. By Lemma~\ref{lem:conflict-swap}, the conflict elimination procedure performs at most \(|\mathcal{B}|\leq |V|\) swaps, and the final shortcutting procedure is also polynomial.
\end{proof}

\subsection{\(\mathbf{(3,2)}\)-Approximation for Metric Airports and Railways Problem}
\label{sec:improved-ar-bicriteria}

In this section, we show that the construction developed in Section~\ref{sec:direct-three-three} yields an improved bicriteria approximation for metric AR. Since every city has unit demand, we can form blocks of equal size and allow each airport to receive several blocks. We implement this capacitated assignment using a minimum cost bipartite matching in which every potential airport is represented by several identical copies. This gives the following parameterized trade off.

We now prove Corollary~\ref{thm:improved-ar-bicriteria}. Only the block decomposition and the assignment step require a new analysis; the conflict elimination and final construction arguments follow from the corresponding results of Section~\ref{sec:direct-three-three}.

\begin{proof}[Proof of Corollary~\ref{thm:improved-ar-bicriteria}]
Assume \(k<|V|\). Let \(q,s\in\mathbb{Z}_{>0}\) satisfy \(k=qs\), where \(q\) is the maximum number of blocks assigned to an airport and \(s\) is the size of each block.
\emph{Step~1} and \emph{Step~2} of Section~\ref{sec:direct-three-three} apply unchanged to this setting. In \emph{Step~3}, partition each path into consecutive blocks containing exactly \(s\) vertices, leaving a remainder of at most \(s-1\) vertices adjacent to the original airport. If \(F_0\) and \(E_0\) denote the opening and routing costs of the optimal uncapacitated solution, respectively, the cost inherited from this solution after \emph{Step~3} is at most
\begin{equation}
\label{eq:ar-base-cost}
F_0+2E_0
\leq 2(F_0+E_0)
\leq 2\,\mathrm{OPT}(I).
\end{equation}
Let \(\mathcal B\) be the collection of blocks. For every \(u\in V\), create \(q\) copies \(u^1,\ldots,u^q\), and let \(V^{(q)}:=\{u^j:u\in V,\ j\in[q]\}.\) We construct a complete bipartite graph with parts \(\mathcal B,V^{(q)}\). For \(B\in\mathcal B\) and \(u^j\in
V^{(q)}\), define \(d(B,u):=\min_{v\in B}\ell(v,u)\) and assign the edge \((B,u^j)\) with the cost \(\gamma(B,u^j) := d(B,u)+a(u)\mathbf 1_{\{u\notin A_0\}}.\)
As in \emph{Step~4}, we compute a minimum cost matching \(M\) covering every block. If \(B\) is matched to \(u^j\), we assign \(B\) to the real airport \(u\) and write \(\phi(B)=u\). Since \(u\) has \(q\) copies, at most \(q\) blocks are assigned to it. We also choose \(c_B\in\arg\min_{v\in B}\ell(v,\phi(B))\).

We next bound the weight of \(M\). Let \((A^*,R^*)\) be an optimal solution to the original AR instance, and let \(a^*(v)\in A^*\) denote the airport serving \(v\). 
Consider the auxiliary bipartite graph \(G'=(\mathcal{B},A^*)\), where a block \(B\) is adjacent to an airport \(u\in A^*\) whenever \(a^*(v)=u\) for some \(v\in B\). For \(X\subseteq\mathcal{B}\), let \(\mathcal N_{G'}(X)\subseteq A^*\) denote its set of neighboring airports. Since the blocks are disjoint and each contains \(s\) vertices, whereas every airport in the optimal solution serves at most \(k=qs\) vertices, we have
\[ s|X| \leq k|\mathcal N_{G'}(X)| = qs|\mathcal N_{G'}(X)|,
\]
and hence
\( |X|\leq q|\mathcal N_{G'}(X)|. \)
Now replace every airport \(u\in A^*\) by \(q\) copies \(u^1,\ldots,u^q\), each having the same neighbors as \(u\), and let \(G''\) denote the resulting bipartite graph. Thus, for every \(X\subseteq\mathcal{B}\),
\( |\mathcal N_{G''}(X)| = q|\mathcal N_{G'}(X)| \geq |X|. \)
Therefore, \(G''\) satisfies Hall's condition (Lemma~\ref{thm:hall}). Hence, there is a matching \(M^*\) that covers all blocks and assigns each block to a copy of an airport serving at least one of its vertices.

Suppose that \(M^*\) matches \(B\) to a copy of \(u\), and choose a vertex \(v_B\in B\) served by \(u\) in the optimal solution. If \(T_u^*\) is the optimal component rooted at \(u\), the triangle inequality gives
\(
d(B,u)\leq\ell(v_B,u)\leq\ell(T_u^*).
\)
At most \(q\) blocks are matched to copies of the same airport. Consequently, the total routing cost of \(M^*\) is at most \(q\sum_{T\in R^*}\ell(T)\), and its opening cost contribution is at most \(q\sum_{u\in A^*}a(u)\). It follows that
\begin{equation}
\label{eq:ar-matching-cost}
\gamma(M)
\leq\gamma(M^*)
\leq q\,\mathrm{OPT}(I).
\end{equation}
Although the matching charges \(a(u)\) once for every block assigned to a copy of \(u\), the final solution opens \(u\) only once. Therefore, \(\gamma(M)\) is an upper bound on the actual opening and routing costs introduced by the assignment.

It remains to transform this assignment into the final connected components. The matching is injective on \(V^{(q)}\), although several blocks may be assigned to the same airport. Suppose that a selected airport \(u\) is a conflict in a block \(B'\); thus, \(u=c_{B'}\) and \(\phi(B')=w\neq u\). Let \(B\) be a block matched to a copy \(u^i\) of \(u\), and suppose \(B'\) is matched to a copy \(w^j\) of \(w\). We eliminate the conflict by exchanging these two copies, assigning \(B\) to \(w^j\) and \(B'\) to \(u^i\). This preserves the number of blocks assigned to every airport and hence all assignment capacities. By Lemma~\ref{lem:conflict-swap}, keeping the old connector of \(B\) ensures that the routing cost does not increase and no new conflict is created. Consequently, Lemma~\ref{lem:conflict-swap} yields, in polynomial time, a conflict free assignment of no larger cost.

The shortcutting argument of Lemma~\ref{lem:zero-cost-repair} then applies to every selected airport. The only difference is that several blocks may now be assigned to the same airport \(u\); all of them are attached to \(u\) through their connection edges. Since the
blocks are vertex disjoint paths and each is attached by a single edge, this creates no cycle. Thus, the final components are vertex disjoint trees, each containing exactly one open airport, and their routing cost does not increase.
By inequalities~\eqref{eq:ar-base-cost} and \eqref{eq:ar-matching-cost}, and since the conflict elimination and shortcutting operations do not increase the cost, the final solution satisfies
\[
\operatorname{cost}(A,\mathcal R)
\leq F_0+2E_0+\gamma(M)
\leq 2\,\mathrm{OPT}(I)+q\,\mathrm{OPT}(I)
=(2+q)\,\mathrm{OPT}(I).
\]
It remains to bound the size of each connected component. At most \(q\) blocks are assigned to any airport \(u\), and each contains exactly \(s\) vertices. Hence, these blocks contain at most \(qs=k\) vertices in total. If \(u\) is the original airport of a nonempty remainder \(Q\), then \(|Q|\leq s-1\), and therefore
\(
|V(T)|\leq k+s-1
<k+s
=\left(1+\frac{1}{q}\right)k.
\)
Otherwise, if \(u\) is not already contained in one of its assigned blocks, the final construction adds only the single vertex \(u\). Since \(s\geq1\), we obtain
\(
|V(T)|\leq k+1
\leq k+s
=\left(1+\frac{1}{q}\right)k.
\)
A component consisting only of a remainder contains at most \(s-1\) vertices and satisfies the bound.

Finally, the expanded matching graph has at most \(|V|\) block vertices and \(q|V|\) airport copy vertices. We have \(q\leq k<|V|\), so its size is polynomial in \(|V|\). All remaining operations are polynomial by the corresponding arguments in Section~\ref{sec:direct-three-three}. Taking \(q=1\) gives the claimed \((3,2)\)-bicriteria approximation.
\end{proof}

\section{Airports and Railways on Tree Metrics}\label{sec:ar-tree}

Throughout this section $k\ge 2$. Let $T=(V,E_T)$ be the tree inducing the metric, rooted at an arbitrary vertex $r$,
and let $n=|V|$. For an edge $e$, let $T_e$ be the subtree below $e$.

\subparagraph{Assignments, labelings, and the lower bound.}
Let $A\subseteq V$ be a set of airports and let $q:V\to\{0,\dots,k-1\}$ be an assignment,
where for $u\in A$, $q(u)$ is the number of non airport cities assigned to $u$ (the values $q(v)$, $v\notin A$, are unused).
The pair $(A,q)$ is \emph{admissible} if $\sum_{u\in A}q(u)=|V\setminus A|$.
It induces the labeling $\lambda:V\to\mathbb{Z}$,
\[
\lambda(v):=\begin{cases}1,& v\notin A,\\ -q(v),& v\in A.\end{cases}
\]
Intuitively, every non airport city supplies one unit and every airport $u$ absorbs $q(u)$ units. For $U\subseteq V$
write $\lambda(U):=\sum_{v\in U}\lambda(v)$ for the \emph{balance} of $U$. For a tree $\Gamma$ we abbreviate
$\lambda(\Gamma):=\lambda(V(\Gamma))$. Admissibility is equivalent to $\lambda(V)=0$.
For an edge $e$, the balance $B_e:=\lambda(T_e)$ is the net number of units that must leave $T_e$ (if $B_e>0$)
or enter it (if $B_e<0$).

A connected component of an AR solution contains at most $k-1$ non airport cities, so at least
$r_e:=\lceil |B_e|/(k-1)\rceil$ components must cross $e$. Define
\begin{equation}\label{eq:LB}
\mathrm{LB}(A,q):=\sum_{u\in A}a(u)+\sum_{e\in E_T} r_e\,\ell(e),
\qquad
\mathrm{LB}^*:=\min_{(A,q)\ \text{admissible}}\mathrm{LB}(A,q).
\end{equation}

\begin{lemma}\label{lem:lb}
Let $S=(A,R)$ be a feasible AR solution. For $u\in A$ let $q(u)$ be the number of non airport cities in the
component of $u$. Then $(A,q)$ is admissible and $\mathrm{LB}(A,q)\le \mathrm{cost}(S)$.
In particular, $\mathrm{LB}^*\le \mathrm{OPT}_{AR}$. 
\end{lemma}

\begin{proof}
Since every component has at most $k$ cities, $0\le q(u)\le k-1$, and since the components
partition $V$, $\sum_{u\in A}q(u)=|V\setminus A|$. Hence $(A,q)$ is admissible, and its
opening cost equals that of $S$.

Fix an edge $e\in E_T$ and let $C_u$ be the component of $u\in A$. Define
$\Delta_e(u):=\lambda\big(C_u\cap V(T_e)\big)$, so that $B_e=\sum_{u\in A}\Delta_e(u)$.
If $C_u$ lies entirely on one side of $e$, then $\Delta_e(u)=0$: either $C_u\cap V(T_e)=\emptyset$,
or $C_u\subseteq V(T_e)$ and its balance is $q(u)-q(u)=0$.
If $C_u$ crosses $e$, then $\Delta_e(u)$ equals either the number of non airport cities of $C_u$ inside $T_e$
(when $u\notin V(T_e)$) or minus the number of non airport cities of $C_u$ outside $T_e$ (when $u\in V(T_e)$);
in both cases $|\Delta_e(u)|\le q(u)\le k-1$. Let $c_e$ be the number of components crossing $e$. Then
$|B_e|\le (k-1)c_e$, i.e., $r_e\le c_e$.

Every crossing component contains a railway edge $xy$ whose tree path $P_T(x,y)$ contains $e$, and
these edges are distinct for distinct components. Hence $c_e\le m_e:=|\{xy\in E(R): e\in P_T(x,y)\}|$,
where $E(R)$ is the union of the edge sets of the trees in $R$.
Because $\ell$ is the tree metric, $\ell(xy)=\sum_{e\in P_T(x,y)}\ell(e)$, so
$\sum_{xy\in E(R)}\ell(xy)=\sum_{e}m_e\ell(e)\ge\sum_e r_e\ell(e)$.
Adding the opening costs gives $\mathrm{LB}(A,q)\le\mathrm{cost}(S)$.
\end{proof}

\subparagraph{Step 1: Minimizing $\mathrm{LB}$ by dynamic programming.}
The dynamic program works on rooted trees $\Gamma$ that are built up from single vertices.
A \emph{labeling} of $V(\Gamma)$ is a function $\lambda:V(\Gamma)\to\{1,0,-1,\dots,-(k-1)\}$.
The value $\lambda(v)=1$ means that $v$ is a non airport city; a value $\lambda(v)=-j\le 0$ means that $v$ is an airport
with load $j$. Thus $A_\lambda:=\{v\in V(\Gamma):\lambda(v)\le 0\}$ is the set of airports of $\lambda$.
For a rooted tree $\Gamma$ with root $\rho$, let $\Gamma_e$ denote the subtree of $\Gamma$ below an edge $e$, and define
\[
\mathrm{cost}_\lambda(\Gamma):=\sum_{u\in A_\lambda}a(u)+\sum_{e\in E(\Gamma)}\Big\lceil\frac{|\lambda(\Gamma_e)|}{k-1}\Big\rceil\ell(e).
\]
This is the part of $\mathrm{LB}$ that is determined inside $\Gamma$: the opening costs of its airports plus the
edge terms $r_e\ell(e)$ of its own edges. The edge above $\rho$ (if any) is deliberately \emph{not} included; it
will be charged later, when it is created and the balance below it is known.
For $\Gamma=T$ and the labeling $\lambda$ induced by an admissible pair $(A,q)$, we have $\mathrm{cost}_\lambda(T)=\mathrm{LB}(A,q)$.

For \(z\in\{-n,\ldots,n\}\), the table entry \(D_\Gamma(z)\) is computed by the recurrence below. Lemma~\ref{lem:dp} proves that the final entry satisfies \(D_T(0)=LB^*\).

\emph{Base case.} If $\Gamma$ is a single vertex $v$, then
\[
D_v(1)=0,\qquad D_v(-j)=a(v)\ \ (j=0,\dots,k-1),\qquad D_v(z)=+\infty\ \text{otherwise.}
\]
The entry $z=1$ means that $v$ is a non airport city ($\lambda(v)=1$); it opens no airport and has no
edges inside $\Gamma$, so it costs nothing. The entries $z=-j$ mean that $v$ is an airport with load $q(v)=j$
($\lambda(v)=-j$); the only cost is the opening cost $a(v)$, independent of $j$. All other balances are
impossible for a single vertex.

\emph{Join.} For rooted trees $\Gamma_1,\Gamma_2$ with roots $\rho_1,\rho_2$, let $\Gamma_1\oplus\Gamma_2$ be the tree
obtained by adding the edge $\rho_1\rho_2$, rooted at $\rho_1$ (so $\rho_2$ becomes a child of $\rho_1$). Then
\begin{equation}\label{eq:join}
D_{\Gamma_1\oplus\Gamma_2}(z)=\min_{\substack{x+y=z\\ x,y\in\{-n,\dots,n\}}}
\Big\{D_{\Gamma_1}(x)+D_{\Gamma_2}(y)+\Big\lceil\frac{|y|}{k-1}\Big\rceil\ell(\rho_1\rho_2)\Big\}.
\end{equation}
Here $x$ and $y$ are the balances of the two parts, which add up to $z$, and $D_{\Gamma_1}(x)+D_{\Gamma_2}(y)$
is the cost inside the two parts. The last term charges the new edge $\rho_1\rho_2$: the subtree below it is
$\Gamma_2$, whose balance is $y$, so $r_{\rho_1\rho_2}=\lceil|y|/(k-1)\rceil$. Note that this term depends only on $y$,
not on which vertices of $\Gamma_2$ are airports or on how many children $\rho_2$ has; this is why the table of
a tree suffices and its internal structure can be forgotten.

Every rooted tree with more than one vertex is $\Gamma_1\oplus\Gamma_2$ for two smaller rooted trees
(remove the edge from the root to its last child). So \eqref{eq:join} defines $D_\Gamma$ for every rooted
tree $\Gamma$ by induction on $|V(\Gamma)|$. The algorithm computes $D_T$ in this way and outputs $D_T(0)$,
together with a labeling recovered by tracing back the minimizers in \eqref{eq:join}. The condition $z=0$ at
the root is exactly the requirement $\sum_{u\in A}q(u)=|V\setminus A|$ that the labeling be admissible.

\begin{lemma}\label{lem:dp}
$D_T(0)=\mathrm{LB}^*$, and the labeling recovered from the dynamic program is induced by an
admissible pair $(A,q)$ with $\mathrm{LB}(A,q)=\mathrm{LB}^*$. The running time is $O(n^3)$. (Proof in Appendix~\ref{sec:appendix:ar-tree})
\end{lemma}

\noindent
Fix the pair $(A,q)$ returned by the dynamic program, with balances $B_e=\lambda(T_e)$ and $r_e=\lceil|B_e|/(k-1)\rceil$, and write
$F:=\sum_{u\in A}a(u)$ and $R_\mathrm{LB}:=\sum_{e\in E_T}r_e\ell(e)$. Then $F+R_\mathrm{LB}=\mathrm{LB}^*\le\mathrm{OPT}_{AR}$ by
Lemmas~\ref{lem:lb} and~\ref{lem:dp}.

\subparagraph{Step 2: Assigning cities to the selected airports.}
The dynamic program determines the airport set $A$ and the number $q(u)$ of non airport cities that each airport $u\in A$ must serve,
but not which city is served by which airport. We now construct such an assignment by routing one unit
from every non airport city to the airports, so that each airport $u$ receives exactly $q(u)$ units, along paths in $T$.
Since $T$ is a tree, the routing is forced: by flow conservation, the number of units crossing an edge $e$ is exactly $|B_e|$, and all of them cross in the same direction,
namely toward the root if $B_e>0$ and away from it if $B_e<0$. We therefore define an integral flow with these values and decompose it into unit paths,
one for each non airport city; the airport at the end of the path of $v$ is the airport $\sigma(v)$ assigned to $v$.
The paths are the tree paths from $v$ to $\sigma(v)$, so by construction every edge $e$ is used by exactly $|B_e|\le(k-1)r_e$ of them,
which bounds the total length of the paths by $(k-1)R_{\mathrm{LB}}$.

\begin{lemma}\label{lem:assign}
There is an assignment $\sigma:V\setminus A\to A$ such that every airport $u$ receives exactly $q(u)$ cities and
\(\sum_{v\notin A}\ell(v,\sigma(v))\le(k-1)R_{\mathrm{LB}},\)
where $R_{\mathrm{LB}}=\sum_{e\in E_T}r_e\ell(e)$. Moreover, the tree paths from $v$ to $\sigma(v)$, $v\notin A$, can be computed in polynomial time,
and every edge $e\in E_T$ lies on exactly $|B_e|$ of them. (Proof in Appendix~\ref{sec:appendix:ar-tree})
\end{lemma}

\subparagraph{Step 3: Forming equal-size groups of clients.}
For every airport $u\in A$ we add $k-1-q(u)$ \emph{dummy clients} located at $u$ and assign them to $u$. A \emph{client} is either a non airport city or a dummy client.
Clients at the same location are treated as distinct clients, and the distance between two clients is the distance between their locations in $T$.
After this step every airport $u$ is assigned exactly $k-1$ clients.

Next we split the clients into groups that follow the structure of the lower bound. Let $\widehat G=(V,\widehat E)$ be the multigraph that contains $r_e$ parallel copies of every edge $e\in E_T$, each of length $\ell(e)$.
If $r_e=0$, then $e$ has no copy; this is how $\widehat G$ separates into several components.
Let $\mathcal H$ be the set of connected components of $\widehat G$ (an isolated vertex is also a component).
 For the component $H\in\mathcal H$ let
$E_T(H)$ be the set of edges whose copies lie in $H$, and let
\(R_H:=\sum_{e\in E_T(H)}r_e\,\ell(e)\)
be the total length of the edge copies in $H$. Edges with $r_e=0$ contribute nothing to $R_{\mathrm{LB}}$, hence
\begin{equation}\label{eq:sumRH}
\sum_{H\in\mathcal H}R_H=\sum_{e\in E_T}r_e\ell(e)=R_{\mathrm{LB}}.
\end{equation}

It is clear that every assignment path of \emph{Step~2} lies inside a single component. 
In particular, every non airport city lies in the same component as its airport $\sigma(v)$ (note $v\neq\sigma(v)$), so every component $H$ contains at least one airport.
Let $A_H:=A\cap V(H)$ and $h:=|A_H|$. All clients assigned to the airports in $A_H$ are located in $H$ (dummy clients are located at their airport), and no other clients are located in $H$. Hence $H$ contains exactly $h(k-1)$ clients.

For every $H\in\mathcal H$ we build a cyclic order of its clients. Doubling every edge copy of $H$ gives a connected Eulerian multigraph of total length $2R_H$.
An Euler tour visits every vertex of $H$; we list the clients in the order in which their locations are first visited (all dummy clients located at an airport are listed together with that airport's first visit), and shortcut all other visits.
By the triangle inequality, the resulting cycle $C_H$ through the $h(k-1)$ clients satisfies $\ell(C_H)\le 2R_H$, where $\ell(C_H)$ includes the distance from the last client back to the first.
Dummy clients are part of $C_H$ and are not removed.
We cut $C_H$ into $h$ paths of exactly $k-1$ consecutive clients each. There are $k-1$ ways to do this, one for each choice of the first client among the first $k-1$ clients;
we choose the one minimizing the total length of the resulting paths. Let $\mathcal Q_H=\{P^H_1,\dots,P^H_h\}$ be the resulting set of paths.
Each path consists of exactly $k-1$ clients, real or dummy, and its length is measured between the locations of consecutive clients.
(The dummy clients will be deleted only in \emph{Step~5}.)

\begin{lemma}\label{lem:paths}
For every $H\in\mathcal H$, the paths in $\mathcal Q_H$ satisfy
$\sum_{i=1}^{h}\ell(P^H_i)\le 2\big(1-\tfrac1{k-1}\big)R_H$. 
\end{lemma}
\begin{proof}
Let $N:=h(k-1)$, let $x_1,\dots,x_N$ be the clients in the cyclic order of $C_H$ with indices modulo $N$.
For $j\in\{1,\dots,k-1\}$ let $L_j$ be the total length of the $h$ paths obtained by cutting $C_H$ into blocks of $k-1$ consecutive clients starting at $x_j$.
This cutting removes exactly the $h$ edges $x_tx_{t+1}$ with $t\equiv j-1\pmod{k-1}$, and keeps all other edges of $C_H$, so
\[
L_j=\ell(C_H)-\sum_{t\equiv j-1\ (\mathrm{mod}\ k-1)}\ell(x_tx_{t+1}).
\]
Every edge $x_tx_{t+1}$ is removed for exactly one value of $j$ and kept for the other $k-2$ values. Hence $\sum_{j=1}^{k-1}L_j=(k-2)\,\ell(C_H)$, and
\[
\min_jL_j\le\frac{k-2}{k-1}\,\ell(C_H)=\Big(1-\frac1{k-1}\Big)\ell(C_H)\le2\Big(1-\frac1{k-1}\Big)R_H.
\]
The cutting chosen in Step 3 minimizes the total length over all $j$, which proves the claim. For $k=2$ every path consists of a single client, so both sides are zero.
\end{proof}

\subparagraph{Step 4: Matching the paths to the airports.}
Fix a component $H\in\mathcal H$ with airport set $A_H=A\cap V(H)$ and path set $\mathcal Q_H$, where $|\mathcal Q_H|=|A_H|=h$.
We extend the assignment $\sigma$ of \emph{Step~2} to the dummy clients by assigning each dummy client to the airport at which it was added,
so that every client in $H$, real or dummy, is assigned to exactly one airport of $A_H$.
We now decide which path will be served by which airport. Let $J_H$ be the bipartite graph with parts $\mathcal Q_H$ and $A_H$, where $P\in\mathcal Q_H$ is adjacent to $u\in A_H$
if $P$ contains at least one client assigned to $u$, i.e., $P\cap\sigma^{-1}(u)\neq\emptyset$. For such an edge define
\(
d(P,u):=\min_{x\in P:\ \sigma(x)=u}\ell(x,u),
\)
the distance from $u$ to the closest client of $P$ that is assigned to $u$; this is $0$ if $P$ contains a dummy client of $u$.
We compute a minimum cost perfect matching $M_H$ in $J_H$ with respect to $d$, and write $\phi(P)=u$ if $P$ is matched to $u$.
Thus every path is assigned to exactly one airport and every airport to exactly one path. In \emph{Step~5}, the path $P$ is connected to $\phi(P)$ through a closest client $x\in P$ with $\sigma(x)=\phi(P)$, at cost $d(P,\phi(P))$.

\begin{lemma}\label{lem:match}
For every $H\in\mathcal H$, the graph $J_H$ contains a perfect matching, and the minimum cost perfect matching $M_H$ has cost at most $R_H$.
\end{lemma}
\begin{proof}
For $P\in\mathcal Q_H$ and $u\in A_H$ let $n_{P,u}:=|\{x\in P:\sigma(x)=u\}|$, and let $\widetilde J_H$ be the bipartite multigraph on $\mathcal Q_H\cup A_H$ in which $(P,u)$ has multiplicity $n_{P,u}$.
Its underlying simple graph is $J_H$. Every path contains exactly $k-1$ clients, each assigned to an airport of $A_H$, and every airport of $A_H$ is assigned exactly $k-1$ clients, each lying on exactly one path of $\mathcal Q_H$. Hence
\[
\sum_{u\in A_H}n_{P,u}=k-1\ \ (P\in\mathcal Q_H),\qquad \sum_{P\in\mathcal Q_H}n_{P,u}=k-1\ \ (u\in A_H),
\]
i.e., $\widetilde J_H$ is $(k-1)$-regular.

Now we show how to extract $k-1$ edge-disjoint perfect matchings from $\widetilde J_H$. For $X\subseteq\mathcal Q_H$ with neighbor set $N(X)$, the $(k-1)|X|$ edges leaving $X$ end in $N(X)$, and each vertex of $N(X)$ is incident to exactly $k-1$ edges. Hence $(k-1)|X|\le(k-1)|N(X)|$, i.e., $|X|\le|N(X)|$.
By the Hall Theorem (Lemma~\ref{thm:hall}) the underlying graph $J_H$ has a perfect matching.
Removing one copy of each matched edge leaves a $(k-2)$-regular bipartite multigraph, and repeating the argument decomposes $\widetilde J_H$ into $k-1$ edge-disjoint perfect matchings $M_1,\dots,M_{k-1}$.
Each $M_j$ is a perfect matching of $J_H$, since an edge of $J_H$ is present if and only if its multiplicity is positive.

Now we investigate the cost of these matchings. Give every copy of an edge $(P,u)$ of $\widetilde J_H$ the cost $d(P,u)$. Each client $x\in P$ with $\sigma(x)=u$ accounts for one copy of $(P,u)$, and $d(P,u)\le\ell(x,u)$.
The matchings $M_j$ use every copy exactly once, so, summing over the clients in $H$ and noting that dummy clients are located at their airport and contribute $0$,
\[
\sum_{j=1}^{k-1}\mathrm{cost}(M_j)=\sum_{P,u}n_{P,u}\,d(P,u)\le\sum_{x\text{ client in }H}\ell(x,\sigma(x))=\sum_{v\notin A,\ v\in V(H)}\ell(v,\sigma(v)).
\]
By Step 2, the assignment paths of the cities of $H$ lie in $H$, and exactly $|B_e|$ of them use each edge $e\in E_T(H)$. Since $|B_e|\le(k-1)r_e$,
\[
\sum_{v\notin A,\ v\in V(H)}\ell(v,\sigma(v))=\sum_{e\in E_T(H)}|B_e|\,\ell(e)\le(k-1)\sum_{e\in E_T(H)}r_e\ell(e)=(k-1)R_H.
\]
Since $M_H$ is a minimum-cost perfect matching of $J_H$ and every $M_j$ is one,
\[
\mathrm{cost}(M_H)\le\min_j\mathrm{cost}(M_j)\le\frac1{k-1}\sum_{j=1}^{k-1}\mathrm{cost}(M_j)\le R_H.\qedhere
\]
\end{proof}

\subparagraph{Step 5: Constructing the AR solution.}
Fix $H\in\mathcal H$, a path $P\in\mathcal Q_H$, and let $u:=\phi(P)$. By the definition of $J_H$, $P$ contains a client assigned to $u$.
Choose a \emph{connector} $c_P\in\arg\min_{x\in P:\,\sigma(x)=u}\ell(x,u)$, so that $\ell(c_P,u)=d(P,u)$.
We build a component $C_P$ from $P$ and $u$ as follows (recall that $u$ is an airport, hence not a client, and $u$ does not occur on any path).
\begin{itemize}
\item If $c_P$ is a real city, we add the edge $\{c_P,u\}$ to $P$.
\item If $c_P$ is a dummy client, it is located at $u$; we replace this one occurrence on the path by the vertex $u$ itself, and no extra edge is needed.
\end{itemize}
After this has been done for all paths, we delete all remaining dummy clients and shortcut: if a deleted client has two neighbors on its path, we join them directly.
(A dummy client has degree at most two at this point, since the only edge added to a path is the connection edge at a real city $c_P$.)
If a path contains no real client, its component consists of the single airport $u$. The output is $(A,\mathcal R)$, where $\mathcal R$ consists of all components $C_P$.

\begin{lemma}\label{lem:comp}
For every $H\in\mathcal H$ and $P\in\mathcal Q_H$ with $u=\phi(P)$, the component $C_P$ is a tree whose vertex set is $\{u\}$ together with the real cities of $P$.
It contains exactly one airport, namely $u$, has at most $k$ vertices, and its length satisfies $\ell(C_P)\le\ell(P)+d(P,u)$. (Proof in Appendix~\ref{sec:appendix:ar-tree})
\end{lemma}

\begin{proof}[Proof of Theorem~\ref{thm:ar-tree}]
Assume $n\ge2$ and $2\le k\le n$; the case $n=1$ is immediate, and a capacity larger than $n$ can be replaced by $n$. Every non airport city is a client on exactly one path, since the paths of $\mathcal Q_H$ partition the clients of $H$ and every city lies in exactly one component $H$.
Every airport $u\in A$ is matched to exactly one path by the perfect matching $M_H$ of its component. Hence the components $C_P$ are vertex disjoint and cover $V$.
By Lemma~\ref{lem:comp}, each of them is a tree with exactly one airport and at most $k$ vertices, so $(A,\mathcal R)$ is a feasible AR solution.
Its opening cost is $F=\sum_{u\in A}a(u)$, since the open airports are exactly the airports of $A$.

Now we analyze the cost of the solution.  Fix $H\in\mathcal H$. By Lemma~\ref{lem:comp}, the components built from $\mathcal Q_H$ have total length at most
$\sum_{P\in\mathcal Q_H}\ell(P)+\sum_{P\in\mathcal Q_H}d(P,\phi(P))$.
The first sum is at most $2\big(1-\tfrac1{k-1}\big)R_H$ by Lemma~\ref{lem:paths}, and the second is the cost of $M_H$, which is at most $R_H$ by Lemma~\ref{lem:match}.
Hence the routing cost arising from $H$ is at most $\big(3-\tfrac2{k-1}\big)R_H$.
Summing over $H$ and using $\sum_{H\in\mathcal H}R_H=R_{\mathrm{LB}}$ (equation~\eqref{eq:sumRH}), the total routing cost is at most $\big(3-\tfrac2{k-1}\big)R_{\mathrm{LB}}$.
Let $\mathrm{ALG}:=\mathrm{cost}(A,\mathcal R)$. Since $3-\tfrac2{k-1}\ge1$ for $k\ge2$ and $F\ge0$,
\[
\mathrm{ALG}\le F+\Big(3-\frac2{k-1}\Big)R_{\mathrm{LB}}\le\Big(3-\frac2{k-1}\Big)(F+R_{\mathrm{LB}})=\Big(3-\frac2{k-1}\Big)\mathrm{LB}^*\le\Big(3-\frac2{k-1}\Big)\mathrm{OPT}_{AR}.
\]
The equality uses $F+R_{\mathrm{LB}}=\mathrm{LB}^*$, which holds because the dynamic program returns a minimizing pair (Lemma~\ref{lem:dp}), and the last inequality is Lemma~\ref{lem:lb}.

Step 1 takes $O(n^3)$ time by Lemma~\ref{lem:dp}. There are $|A|(k-1)\le n^2$ clients, since each airport has $k-1$ of them (real or dummy), so the multigraph $\widehat G$ has at most $\sum_e r_e\le n\cdot n$ edge copies, and all remaining steps (flow decomposition, Euler tours and shortcutting, evaluating the $k-1$ cuttings, minimum-cost perfect matching in $J_H$, and the construction of the components) are polynomial.
\end{proof}

\subsection{APX-Hardness of Airports and Railways problem}
\label{sec:apx-hard-ar-tree}
We now prove Theorem~\ref{thm:apx-hard-ar-tree} via a gap-preserving reduction from Gap-\(3\)-Partition.

\begin{proof}[Proof of Theorem~\ref{thm:apx-hard-ar-tree}]
We give a gap-preserving reduction from \textsc{Gap-3-Partition}, see~\cite{FF15,GJ79,Pet94}.
There exists a constant \(r>1\) such that it is NP-hard to distinguish between instances \(s_1,\ldots,s_{3m}\) and \(B\) satisfying \(\frac{B}{4}<s_i<\frac{B}{2}\) for every \(i\in[3m]\) and \(\sum_{i=1}^{3m}s_i=mB\), for which either
\begin{itemize}
    \item \textsc{YES:} there exists a partition \(T_1,\ldots,T_m\) of \([3m]\) into triples such that \(\sum_{i\in T_j}s_i=B\) for every \(j\in[m]\);
    \item \textsc{NO:} every collection of pairwise disjoint triples \(T_1,\ldots,T_{\kappa}\subseteq[3m]\) satisfying \(\sum_{i\in T_j}s_i=B\) for every \(j\in[\kappa]\) has \(\kappa\le m/r\).
\end{itemize}
The integers may be assumed polynomially bounded in \(m\).

\noindent Fix constants \(0<\gamma<1-\frac1r\) and \(0<\eta<\frac14\), and set \(K:=B+1\) and \(\varepsilon:=\eta\gamma/B\).
We construct a weighted tree \(T\).
Create \(m\) vertices \(p_1,\ldots,p_m\), connect each \(p_j\), \(j\ge2\), to \(p_1\) by an edge of length \(\varepsilon\), and call \(p_1,\ldots,p_m\) the cheap airports.
For each item \(s_i\), create a set \(X_i\) of \(s_i\) vertices, choose one vertex \(x_i\in X_i\), connect \(x_i\) to \(p_1\) by an edge of length \(1\), and connect every vertex of \(X_i\setminus\{x_i\}\) to \(x_i\) by an edge of length \(\varepsilon\).
Distances in the AR instance are the tree distances in \(T\), and the capacity is \(K\).
Set \(a(p_j)=1\) for every \(j\), and \(a(v)=H:=5m\) for every other vertex.
Since \(\sum_i s_i=mB\), the instance contains \(m(B+1)=mK\) cities.

We first note a simple property of this metric.
If a set \(S\) contains one cheap airport and \(t\) item vertices belonging to exactly \(q\) distinct groups \(X_i\), then
\begin{equation}
\label{eq:item-group-mst-bound}
q\le \operatorname{mst}(S)\le q+2\varepsilon t.
\end{equation}
For the lower bound, contract all \(\varepsilon\)-edges.
The cheap airports then coincide at the root, while every represented item group remains at distance \(1\), so connecting \(q\) groups costs at least \(q\).
For the upper bound, connect one representative of each represented group to the cheap airport, at cost at most \(1+2\varepsilon\), and connect the remaining vertices of that group to its representative, at cost at most \(2\varepsilon\) per vertex.
This gives~\eqref{eq:item-group-mst-bound}.

\smallskip
\noindent\textbf{Yes case.}
Suppose the items can be partitioned into \(m\) triples of sum \(B\).
For each triple, form one component containing the three corresponding groups and one distinct cheap airport.
Each component has \(B+1=K\) cities and is therefore feasible.
By~\eqref{eq:item-group-mst-bound}, its routing cost is at most \(3+2\varepsilon B=3+2\eta\gamma\).
Hence \(\operatorname{OPT}_{\mathrm{Yes}}\le m(4+2\eta\gamma)\).

\smallskip
\noindent\textbf{No case.}
Any solution opening an expensive airport has cost at least \(H=5m>m(4+\gamma/2)\), so consider a solution using only cheap airports.
Since there are \(mK\) cities and every component contains at most \(K\) cities, at least \(m\) components are necessary.
There are only \(m\) cheap airports, and each component contains exactly one airport, hence the solution has exactly \(m\) components, opens all cheap airports, and every component contains exactly \(B\) item vertices.
Item groups may be split among these components.

For each \(i\), let \(h_i\) be the number of components intersecting \(X_i\), and define \(X:=\sum_{i=1}^{3m}(h_i-1)\).
Thus, \(3m+X=\sum_i h_i\) is the total number of item--component incidences.
Call a component \emph{clean} if every item group it intersects is entirely contained in it.
A clean component contains exactly \(B\) item vertices; since \(\frac{B}{4}<s_i<\frac{B}{2}\), it therefore consists of exactly three complete item groups whose sizes sum to \(B\).
Hence each clean component gives a valid triple of the \textsc{Gap-3-Partition} instance.
As these triples are pairwise disjoint, there are at most \(m/r\) clean components.
Therefore, more than \(\gamma m\) components are non-clean, since \(\gamma<1-1/r\).

Every non-clean component intersects some split group \(X_i\), that is, some group with \(h_i\ge2\).
Thus \(\gamma m<\sum_{i:h_i\ge2}h_i\le2\sum_{i:h_i\ge2}(h_i-1)=2X\), and hence \(X>\gamma m/2\).
If \(g(C)\) is the number of item groups intersecting component \(C\), the lower bound in~\eqref{eq:item-group-mst-bound} gives routing cost at least \(g(C)\).
Consequently, the total routing cost is at least \(\sum_C g(C)=\sum_i h_i=3m+X>m(3+\gamma/2)\).
Adding the opening cost \(m\), we obtain \(\operatorname{OPT}_{\mathrm{No}}>m\left(4+\frac{\gamma}{2}\right)\).

\[
\frac{\operatorname{OPT}_{\mathrm{No}}}{\operatorname{OPT}_{\mathrm{Yes}}}
>
\frac{4+\gamma/2}{4+2\eta\gamma}
=
1+\frac{\gamma(1/2-2\eta)}{4+2\eta\gamma}.
\]
Since \(\eta<1/4\), the last term is \(1+\delta\) for the constant \(\delta:=\frac{\gamma(1/2-2\eta)}{4+2\eta\gamma}>0\).
Thus, a polynomial-time \((1+\delta)\)-approximation for AR on tree metrics would distinguish the two cases of \textsc{Gap-3-Partition}, unless \(\mathrm{P}=\mathrm{NP}\).
\end{proof}

\bibliography{ref.bib}

\appendix
\section{Details of Section~\ref{sec:direct-three-three} (Metric ARUD)}
\label{sec:appendix:direct-three-three}
\begin{proof}[Proof of Lemma~\ref{lem:weighted-assignment-cost}]
Let $\phi:\mathcal{B}\to V$ denote the assignment induced by the minimum cost matching computed in Step~4. We show that there exists a matching $\psi:\mathcal{B}\to A^*$ whose assignment cost is at most $\mathrm{OPT}$. By the minimality of $\phi$, this will imply that the assignment cost of $\phi$ is also at most $\mathrm{OPT}$.
Let \((A^*,R^*)\) be an optimal capacity-respecting ARUD solution. For every \(v\in V\), let \(a^*(v)\in A^*\) denote the unique airport serving \(v\) in this solution. For each \(u\in A^*\), let \(T_u^*\in R^*\) be the component rooted at \(u\).
Construct an auxiliary bipartite graph with parts \(\mathcal{B}\) and \(A^*\), where a block \(B\) is adjacent to an
airport \(u\) if \(a^*(v)=u\) for some \(v\in B\). We claim that this graph contains a matching covering all blocks. Consider any \(\mathcal{S}\subseteq\mathcal{B}\), and let \(\mathcal N(\mathcal{S})\subseteq A^*\) be its set of neighboring airports. Since the blocks are vertex disjoint and \(b(B)\geq k\) for every \(B\in\mathcal{B}\), we have
\(
k|\mathcal{S}|
\leq
\sum_{B\in\mathcal{S}}b(B)
=
b\left(\bigcup_{B\in\mathcal{S}}B\right).
\)
Every vertex in this union is served by an airport in \(\mathcal N(\mathcal{S})\). Since each optimal component has total demand at
most \(k\),
\[
b\left(\bigcup_{B\in\mathcal{S}}B\right)
\leq
\sum_{u\in \mathcal N(\mathcal{S})} b(V(T_u^*))
\leq
k|\mathcal N(\mathcal{S})|.
\]
Consequently, \(|\mathcal N(\mathcal{S})|\geq|\mathcal{S}|\), by Lemma~\ref{thm:hall}, there exist a matching covering \(\mathcal{B}\). Let \(\psi:\mathcal{B}\to A^*\) denote the resulting matching. For each block \(B\), choose a vertex \(v_B\in B\) that is served by \(\psi(B)\) in the optimal solution. By the definition of \(d\) and the triangle inequality,
\[
d(B,\psi(B))
\leq
\ell(v_B,\psi(B))
\leq
\ell(T_{\psi(B)}^*).
\]
Because \(\psi\) is matching, each optimal component appears at most once. Hence,
\(
\sum_{B\in\mathcal{B}}d(B,\psi(B))
\leq
\sum_{T\in R^*}\ell(T).
\)
Similarly, each airport in \(A^*\) is assigned to at most one block, and airports belonging to \(A_0\) incur no additional opening cost. Therefore,
\[
\sum_{B\in\mathcal{B}}
\begin{cases}
0, & \psi(B)\in A_0,\\
a(\psi(B)), & \psi(B)\notin A_0
\end{cases}
\leq
\sum_{u\in A^*}a(u).
\]
Combining the two bounds gives
\[
\sum_{B\in\mathcal{B}}\gamma(B,\psi(B))
\leq
\sum_{u\in A^*}a(u)
+
\sum_{T\in R^*}\ell(T)
=
\mathrm{OPT}.
\]
Thus, \(\psi\) is a matching considered whose assignment cost is at most \(\mathrm{OPT}\). Since Step~4 computes a
minimum cost matching, its assignment cost is also at most \(\mathrm{OPT}\).
\end{proof}

\begin{proof}[Proof of Lemma~\ref{lem:zero-cost-repair}]
At the beginning of Step~6, every block and every nonempty remainder is represented by its corresponding subpath. These subpaths are vertex disjoint and together cover \(V\). For each block \(B\), the connection edge \(\{c_B,\phi(B)\}\) is included whenever \(\phi(B)\notin B\).

Consider a selected airport \(u=\phi(B)\). If \(u\in B\), it already belongs to the block it serves, and no modification is needed. Suppose that \(u\) lies in another block \(C\neq B\). Since the assignment is conflict-free, \(u\neq c_C\). We remove \(u\) from the subpath representing \(C\). If \(u\) has two path neighbors \(x\) and \(y\), we replace \(\{x,u\}\) and \(\{u,y\}\) by \(\{x,y\}\); if \(u\) is an endpoint, we simply delete its incident path edge. The triangle inequality gives \(\ell(x,y)\leq \ell(x,u)+\ell(u,y)\), so this operation does not increase the path length. The airport \(u\) remains attached to the block \(B\) through the connection edge \(\{c_B,u\}\).

Now suppose that \(u\in Q_i\). If \(u\neq r_i\), we remove \(u\) from the remainder subpath in the same way and attach it to \(B\) through \(\{c_B,u\}\). The original airport \(r_i\) remains in \(Q_i\). If \(u=r_i\), we keep \(r_i\) in \(Q_i\), and the connection edge \(\{c_B,r_i\}\) joins \(B\) and \(Q_i\) into one component rooted at \(r_i\).

If several selected airports must be removed from the same subpath, we retain the order of the remaining vertices and connect consecutive remaining vertices directly. Repeated application of the triangle inequality shows that the resulting path is no longer than the original one. No block becomes empty: if its connector is selected for another block, it would be a conflict; otherwise, the connector is not removed. Similarly, every nonempty remainder retains its original airport \(r_i\).

Every vertex therefore either remains in its original subpath or is removed from that subpath and attached to the unique block it serves. Hence, the resulting components are vertex disjoint and together cover \(V\). Each component is either a block containing its assigned airport, a block joined to its assigned airport by one connection edge, a block joined to a remainder by one connection edge, or an unjoined remainder. Since each such component is obtained by joining one or two paths with at most one additional edge, it is a tree.

Finally, we open the airports selected by the assignment and retain each original airport that roots a nonempty unjoined remainder. Every other original airport is closed. Injectivity of \(\phi\) ensures that each block receives exactly one selected airport, while each unjoined remainder contains only its original airport. Thus, every resulting tree contains exactly one open airport. The shortcutting does not increase the path lengths, and no additional connection edge is introduced in \emph{Step~6}. Therefore, the total routing cost does not increase in this step.
\end{proof}
\begin{proof}[Proof of Lemma~\ref{lem:three-capacity}]
Fix a block \(B\), let \(u:=\phi(B)\), and let \(K\) be the connected component associated with \(B\). The injectivity of \(\phi\) ensures that no other block is assigned to \(u\). Moreover, Step~6 removes every selected airport from any other block containing it before attaching it to the block it serves. Thus, the only remainder that may be joined to \(B\) is one rooted at \(u\).

If \(u\) does not root a nonempty remainder, then \(V(K)\subseteq B\cup\{u\}\). By Observation~\ref{lem:weighted-block-size} and the assumption \(b(u)\le k\), we obtain \(b(V(K))\le b(B)+b(u)<2k+k=3k.\)
Otherwise, \(u=r_i\) roots a nonempty remainder \(Q_i\), and \(V(K)\subseteq B\cup Q_i\). Since \(b(Q_i)<k\), we have
\(b(V(K))\le b(B)+b(Q_i)<2k+k=3k.\)
Finally, every connected component not associated with a block is obtained from an unjoined remainder \(Q_i\) by possibly removing selected airports. Its total demand is therefore at most \(b(Q_i)<k\). Hence, every connected component has total demand strictly smaller than \(3k\).
\end{proof}

\section{Details of Section~\ref{sec:ar-tree} (Airports and Railways on Tree Metrics)}
\label{sec:appendix:ar-tree}

\begin{proof} [Proof of Lemma~\ref{lem:dp}]
First it is worth noting that if the tables stored all balances in the range $[-kn,n]$, which covers all possible balances that a subtree can have,
then $D_\Gamma(z)$ would equal the minimum of $\mathrm{cost}_\lambda(\Gamma)$ over \emph{all} labelings with balance $z$,
and the induction below would be immediate. The price is a larger running time:
each join would examine $O(k^2n^2)$ pairs $(x,y)$, giving $O(k^2n^3)$ in total (and $O(n^5)$ for $k\le n$).
To keep the $O(n^3)$ bound we store only balances in $[-n,n]$ and restrict attention to a class of labelings whose balances stay in this range.

The \emph{load} of a labeling $\lambda$ is $\mathrm{load}(\lambda):=\sum_{v\in A_\lambda}(-\lambda(v))$, the total number of units absorbed by its airports.
Call $\lambda$ \emph{$n$-bounded} if $\mathrm{load}(\lambda)\le n$.
This class has two properties.
\begin{enumerate}
\item[(P1)] Restrictions of an $n$-bounded labeling to subtrees are $n$-bounded, since the load can only decrease.
\item[(P2)] Every vertex subset $U$ of an $n$-bounded labeling has balance in $[-n,n]$: $\lambda(U)\le|U|\le n$, and
$\lambda(U)\ge-\mathrm{load}(\lambda)\ge-n$.
\end{enumerate}
Note that the load is not a balance: it is a property of the whole labeling, whereas balances are defined for every vertex set.
For an admissible pair $(A,q)$, the induced labeling has load $|V\setminus A|\le n$, so it is $n$-bounded.

We prove, by induction on $|V(\Gamma)|$, that for every rooted tree $\Gamma$ and every $z\in\{-n,\dots,n\}$:
\begin{enumerate}
\item[(i)] (soundness) if $D_\Gamma(z)<\infty$, there is a labeling $\lambda$ of $V(\Gamma)$ with $\lambda(\Gamma)=z$ and $\mathrm{cost}_\lambda(\Gamma)=D_\Gamma(z)$;
\item[(ii)] (completeness) every $n$-bounded labeling $\lambda$ of $V(\Gamma)$ with $\lambda(\Gamma)=z$ satisfies $\mathrm{cost}_\lambda(\Gamma)\ge D_\Gamma(z)$.
\end{enumerate}
For a single vertex both statements hold by the definition of $D_v$.
Now let $\Gamma=\Gamma_1\oplus\Gamma_2$. A labeling $\lambda$ of $V(\Gamma)$ is a pair of labelings $\lambda_1,\lambda_2$ of
$V(\Gamma_1),V(\Gamma_2)$, with $\lambda(\Gamma)=\lambda_1(\Gamma_1)+\lambda_2(\Gamma_2)$.
Every edge of $\Gamma_i$ has the same subtree below it in $\Gamma$ as in $\Gamma_i$, and the new edge $\rho_1\rho_2$ has $\Gamma_2$ below it. Hence
\begin{equation}\label{eq:split}
\mathrm{cost}_\lambda(\Gamma)=\mathrm{cost}_{\lambda_1}(\Gamma_1)+\mathrm{cost}_{\lambda_2}(\Gamma_2)
+\Big\lceil\tfrac{|\lambda_2(\Gamma_2)|}{k-1}\Big\rceil\ell(\rho_1\rho_2).
\end{equation}

(i)\ Let $z\in\{-n,\dots,n\}$ with $D_\Gamma(z)<\infty$. Then the minimum in \eqref{eq:join} is finite, so it is attained by a pair
$(x,y)\in\{-n,\dots,n\}^2$ with $x+y=z$ and $D_{\Gamma_1}(x),D_{\Gamma_2}(y)<\infty$, i.e.,
\[
D_\Gamma(z)=D_{\Gamma_1}(x)+D_{\Gamma_2}(y)+\Big\lceil\tfrac{|y|}{k-1}\Big\rceil\ell(\rho_1\rho_2).
\]
By the induction hypothesis (i) for $\Gamma_1$ and $\Gamma_2$, there are labelings $\lambda_1$ of $V(\Gamma_1)$ and $\lambda_2$ of $V(\Gamma_2)$
with $\lambda_1(\Gamma_1)=x$, $\mathrm{cost}_{\lambda_1}(\Gamma_1)=D_{\Gamma_1}(x)$, $\lambda_2(\Gamma_2)=y$, and $\mathrm{cost}_{\lambda_2}(\Gamma_2)=D_{\Gamma_2}(y)$.
Since $V(\Gamma_1)$ and $V(\Gamma_2)$ are disjoint, $\lambda_1$ and $\lambda_2$ together define a labeling $\lambda$ of $V(\Gamma)$.
Its balance is $\lambda(\Gamma)=x+y=z$, and by \eqref{eq:split}, using $\lambda_2(\Gamma_2)=y$,
\[
\mathrm{cost}_\lambda(\Gamma)=D_{\Gamma_1}(x)+D_{\Gamma_2}(y)+\Big\lceil\tfrac{|y|}{k-1}\Big\rceil\ell(\rho_1\rho_2)=D_\Gamma(z).
\]
This proves (i) for $\Gamma$. (We did not need $\lambda$ to be $n$-bounded.)

(ii)\ Let $\lambda$ be an $n$-bounded labeling of $V(\Gamma)$ with $\lambda(\Gamma)=z$, and let $\lambda_1,\lambda_2$ be its restrictions to $V(\Gamma_1),V(\Gamma_2)$.
By (P1), $\lambda_1$ and $\lambda_2$ are $n$-bounded. Let $x:=\lambda_1(\Gamma_1)$ and $y:=\lambda_2(\Gamma_2)$.
By (P2), $x,y\in\{-n,\dots,n\}$, and $x+y=z$, so $(x,y)$ is one of the pairs over which the minimum in \eqref{eq:join} is taken.
Applying the induction hypothesis (ii) to $\lambda_1$ and $\lambda_2$, i.e., $\mathrm{cost}_{\lambda_1}(\Gamma_1)\ge D_{\Gamma_1}(x)$ and $\mathrm{cost}_{\lambda_2}(\Gamma_2)\ge D_{\Gamma_2}(y)$, we get from \eqref{eq:split}
\[
\mathrm{cost}_\lambda(\Gamma)
=\mathrm{cost}_{\lambda_1}(\Gamma_1)+\mathrm{cost}_{\lambda_2}(\Gamma_2)+\Big\lceil\tfrac{|y|}{k-1}\Big\rceil\ell(\rho_1\rho_2)
\;\ge\; D_{\Gamma_1}(x)+D_{\Gamma_2}(y)+\Big\lceil\tfrac{|y|}{k-1}\Big\rceil\ell(\rho_1\rho_2)
\;\ge\; D_\Gamma(z),
\]
where the last inequality holds because $(x,y)$ is a candidate in the minimum \eqref{eq:join}. This proves (ii) for $\Gamma$.

Now apply this to $\Gamma=T$ and $z=0$. By (i), if $D_T(0)<\infty$ it is the cost of a labeling $\lambda$ with $\lambda(V)=0$.
Setting $A=\{v:\lambda(v)\le0\}$ and $q(u)=-\lambda(u)$ for $u\in A$ gives an admissible pair inducing $\lambda$, with
$\mathrm{LB}(A,q)=D_T(0)$; thus $D_T(0)\ge\mathrm{LB}^*$.
The value $D_T(0)$ is finite, since opening every vertex with load $0$ is admissible.
Conversely, for an admissible $(A,q)$ the induced labeling $\lambda$ has total load $|V\setminus A|\le n$, so it is $n$-bounded, and (ii) gives
$\mathrm{LB}^*\ge D_T(0)$. Hence $D_T(0)=\mathrm{LB}^*$, and the labeling from (i) is a minimizer.

For the running time, each table has $2n+1$ entries, a join \eqref{eq:join} examines $O(n^2)$ pairs $(x,y)$,
and there are $n-1$ joins. This gives $O(n^3)$ time and $O(n^2)$ space for storing the tables and minimizers. Tracing back takes $O(n)$ time.
\end{proof}

\begin{proof}[Proof of Lemma~\ref{lem:assign}]
We construct a flow network as follows.  For an edge $e=pv$ with $v$ the child, put the flow $|B_e|$ on the arc $v\to p$ if $B_e>0$, on the arc $p\to v$ if $B_e<0$,
and no flow if $B_e=0$. Thus every tree edge carries flow in at most one direction, and the net flow \emph{out of} $v$ through the edge $pv$ equals $B_{pv}$.
For a vertex $v$ with children $w$, the net outflow from $v$ in the tree is
\[
B_{pv}-\sum_{w}B_{vw}=\lambda(v),
\]
since $B_{pv}=\lambda(v)+\sum_wB_{vw}$; at the root the same holds because $\lambda(V)=0$.
Hence the flow has net supply $1$ at every non airport city and net demand $q(u)$ at every airport $u\in A$.

Then we add a source $s$ with an arc $s\to v$ of flow $1$ for every $v\notin A$, and a sink $t$ with an arc $u\to t$ of flow $q(u)$ for every $u\in A$.
By the previous paragraph, flow is conserved at every vertex of $V$, and the resulting flow is an integral $s$--$t$ flow of value $|V\setminus A|=\sum_{u\in A}q(u)$.

 The arcs of positive flow within $T$ are an orientation of a subset of the edges of the tree $T$, so they contain no directed cycle.
Since $s$ has no incoming arcs and $t$ has no outgoing arcs, no directed cycle of the network passes through them. Hence the support of the flow is acyclic.

\emph{Decomposition.} An integral $s$--$t$ flow with acyclic support decomposes into $|V\setminus A|$ unit $s$--$t$ paths such that every arc $a$ lies on exactly $f(a)$ of them,
where $f(a)$ is the flow on $a$; it can be computed in polynomial time by repeatedly following arcs of positive flow from $s$ to $t$ and subtracting one unit.
Each path uses only arcs of positive flow. Since each tree edge $e$ carries flow in a single direction, every path crosses $e$ in that direction, and exactly $|B_e|$ paths use $e$ (none if $B_e=0$).
Every $v\notin A$ starts exactly one path, since the arc $s\to v$ has flow $1$,
and exactly $q(u)$ paths end at $u\in A$. Define $\sigma(v):=u$ for the path from $v$ to $u$.

\emph{Cost.} The middle part of each path is a directed path in $T$, hence the unique tree path from $v$ to $\sigma(v)$, so its length is $\ell(v,\sigma(v))$.
Summing over paths and counting each edge once for every path that uses it,
\[
\sum_{v\notin A}\ell(v,\sigma(v))=\sum_{e\in E_T}|B_e|\,\ell(e)\le(k-1)\sum_{e\in E_T}r_e\,\ell(e)=(k-1)R_{\mathrm{LB}},
\]
because $|B_e|\le(k-1)\lceil|B_e|/(k-1)\rceil=(k-1)r_e$.
\end{proof}

\begin{proof}[Proof of Lemma~\ref{lem:comp}]
Before deleting dummy clients, the structure is the path $P$ together with either the pendant edge $\{c_P,u\}$ (real connector) or $u$ in place of the dummy $c_P$ (dummy connector).
In both cases it is a tree, and its length is $\ell(P)+d(P,u)$ in the first case and exactly $\ell(P)$ in the second, since $c_P$ and $u$ have the same location.
Deleting a dummy client of degree at most two and joining its neighbors does not increase the length, by the triangle inequality, and does not disconnect the tree.
The vertices that remain are $u$ and the real cities of $P$. The only airport among them is $u$, since all other vertices of $P$ are non airport cities.
The path $P$ has $k-1$ clients, so $C_P$ has at most $(k-1)+1=k$ vertices.
\end{proof}

\paragraph*{AI Disclosure.}
The authors used ChatGPT (OpenAI) for English-language editing and to assist with mathematical checking, including checking proof steps, clarifying arguments, and identifying gaps or inconsistencies. The authors are responsible for the mathematical results, references, and final text.

\end{document}